\documentclass[conference]{IEEEtran}
\IEEEoverridecommandlockouts
\usepackage{cite}
\usepackage{amsmath,amssymb,amsfonts}
\usepackage{algorithmic}
\usepackage{graphicx}
\usepackage{textcomp}
\usepackage{xcolor}
\usepackage{booktabs}
\usepackage{pgfplots}
\pgfplotsset{compat=1.18}
\usepgfplotslibrary{statistics}
\usepackage{placeins}
\usepackage{array}
\usepackage{graphicx}
\usepackage{hyperref}
\usepackage[caption=false,font=footnotesize]{subfig}
\usepackage{makecell}
\usepackage{tabularx}

\def\BibTeX{{\rm B\kern-.05em{\sc i\kern-.025em b}\kern-.08em
    T\kern-.1667em\lower.7ex\hbox{E}\kern-.125emX}}

\begin{document}
    \bstctlcite{Reference:BSTcontrol}
    
\title{Multi-modal Ensemble Machine Learning Frameworks for High-Energy Solar Energetic Particle Event Classification}

\author{\IEEEauthorblockN{Geetha Punukollu\textsuperscript{1*}, Kangwoo Yi\textsuperscript{1*}, Qin Li\textsuperscript{1}, Haodi Jiang\textsuperscript{2}, Haimin Wang\textsuperscript{1}, Bo Shen\textsuperscript{1**} 
\thanks{\textsuperscript{*}These authors contribute equally to this work}
\thanks{\textsuperscript{**}Dr. Bo Shen is the corresponding author. Email: bo.shen@njit.edu} }
\IEEEauthorblockA{\textsuperscript{1}New Jersey Institute of Technology, Newark, NJ; \textsuperscript{2}Sam Houston State University, Huntsville, TX} 
} 


\maketitle

\begin{abstract}
High-energy solar energetic particle (SEP) events pose substantial risks to space exploration infrastructure. Accurately predicting SEP events remains a challenge in space weather forecasting. In this work, we extended an end-to-end ensemble machine learning framework to predict approximately 100 MeV SEP events, using several optimization methods to improve the model’s predictive performance. In our framework, we used a multi-modal data approach, including tabular, time series, and polygon data. Using these datasets, we conducted a comprehensive study across individual models and the final ensemble model. The best ensemble model achieved a mean accuracy of 86.48\% and a mean TSS of 0.73, while the best model using a single data modality achieved a mean accuracy of 83.71\% and a mean TSS of 0.67. This study provides a comparison of classification models based on distinct solar data modalities to demonstrate how utilizing end-to-end ensemble machine learning frameworks leads to measurable improvements in the accuracy of detecting solar energetic particle events. These findings show the importance of optimization in end-to-end ensemble learning pipelines and reinforce the value of multi-modal data integration for advancing space weather prediction.
\end{abstract}


\section{Introduction}

Solar activity, the primary driver of space weather, affects the near-Earth and heliospheric environment. Solar energetic particle (SEP) events are one of its most consequential manifestations. 
SEP events consist of protons, electrons, and heavy ions accelerated to high energies by intense solar events such as coronal mass ejections (CMEs) and solar flares \cite{Reams_1999, Reams_2013}. 
These particles typically carry energies in the keV–MeV range but can reach the GeV level, requiring spacecraft to carry additional shielding to protect onboard electronics and astronauts. 
While Earth's magnetic field can protect us from harmful space radiation and the solar wind stripping our atmosphere, SEP events can still cause spacecraft anomalies and disrupt navigation systems.
This is critical because we rely on those systems to power businesses, homes, and essential services such as transportation, which has become an integral part of the functioning of our society. 
These events also pose substantial risks in space, negatively affecting any technology released beyond Earth's atmosphere, such as satellites, space missions, astronauts, planetary rovers, landers, probes, and space stations \cite{Siscoe_2000, Berger_2020}.

Being able to predict SEP events is important because of the threats they pose to technological infrastructure and astronauts during space missions. 
Previous studies have investigated SEP occurrence using information from solar science data \cite{Balch_2008, Nunez_2011, Papaioannou_2022, Abduallah_2022}. 
Various methodologies have been developed for studying and predicting SEP events, including physics-based \cite{Aran_2006, Luhman_2007} and empirical models \cite{Ji_2014}. 
Alongside these approaches, machine learning has become increasingly common for analyzing SEP-related observations and distinguishing SEP-producing events from non-SEP events \cite{Lavasa_2021, Ali_2024, Chatterjee_2024, Hosseinzadeh_2024, Hosseinzadeh_2025,2024ApJS..270...31H, 2025ApJ...980..128B, kasapis2026review}.


In this paper, we develop machine learning models for SEP event classification using three complementary types of solar observational data — tabular parameters describing solar and interplanetary conditions, time series measurements of proton flux, and polygon data capturing the spatial characteristics of active regions derived from extreme ultraviolet (EUV) observations. 

For each modality, we train and evaluate a range of classification algorithms with hyperparameter optimization. 
We consider all tuned classifiers when evaluating ensemble configurations, combining their predicted class probabilities through probability averaging.

This allows us to compare the performance of individual, single-modality models against several ensemble configurations, in order to examine how much each data source contributes to overall SEP classification performance and whether combining modalities yields improvements beyond what any single modality can achieve on its own.


This paper is organized as follows. Section~\ref{sec:Related Work} reviews the previous works related to our research. The data are described in Section~\ref{sec:Data}. Section~\ref{sec:Methods} outlines the modeling and evaluation methods. Our modeling performance is presented in Section~\ref{sec:Results}. The conclusion and discussion are presented in Section~\ref{sec:Conclusion_Discussion}.

\begin{table*}[!htbp]\vspace{-0.2in}
    \caption{Data Modalities and Preprocessing Methods}\vspace{-0.1in}
    \label{tab:Data_modality}
    \centering
    \small
    \renewcommand{\arraystretch}{1.0}
    \begin{tabular}{p{2cm} p{4cm} p{11cm}}
        \toprule
        Modality & Data & Preprocessing \\
        \midrule
        Tabular & \raggedright Sunspot count, Active Region Count, Flare Class, flare\ X\text{-}ray\ fluence, flare\ duration, Solar wind speed &
        Convert flare class into categorical features $\rightarrow$ combine the features with the numerical event parameters. Numerical variables are used without additional feature scaling. \\
        \addlinespace
        Time series & \raggedright Fixed-length flux vector ($\sim$71--72 points) per channel (P6, P9, P3) &
        Resample each channel onto a regular time grid $\rightarrow$ interpolate missing measurements and fill boundary gaps $\rightarrow$ convert each sequence to a common fixed length using linear interpolation $\rightarrow$ replace any remaining missing values with the mean calculated from the corresponding training fold. \\
        \addlinespace
        Polygon & \raggedright Grayscale solar-disk snapshot (200$\times$200 px) fetched per event from Helioviewer &
        Crop around the event location $\rightarrow$ apply a fixed intensity threshold to identify the active region $\rightarrow$ retain the largest connected region and recenter it based on its centroid $\rightarrow$ extract spatial features. \\
        \addlinespace        
        \bottomrule
    \end{tabular} \vspace{-0.2in}
\end{table*}

\section{Related Work} \label{sec:Related Work}

Machine learning approaches to SEP prediction have explored a range of input data and model architectures. Lavasa et al. \cite{Lavasa_2021} evaluated a range of machine learning methods for SEP occurrence prediction, including logistic regression (LR) \cite{Cox_1958}, linear and nonlinear support vector machines (SVMs) \cite{Vapnik_2000}, a multilayer perceptron (MLP) \cite{Goodfellow_2016}, decision trees (DT) \cite{Breiman_1984}, random forests (RF) \cite{Breiman_2001}, extremely randomized trees (ET) \cite{Geurts_2006}, and extreme gradient boosting (XGB) \cite{Chen_2016}, using solar flare and CME parameters. 
Among these methods, RF provided the best and most robust performance when both flare and CME information were used. 
Their feature importance analysis further identified CME speed and width and flare X-ray fluence as the most informative predictors of SEP occurrence. 
The best-performing RF model achieved a true skill statistic (TSS) \cite{ALLOUCHE_2006} of 0.75 and a Heidke skill score (HSS) \cite{heidke_1926} of 0.69.

Ali et al. \cite{Ali_2024} examined solar proton event prediction over Solar Cycles 22–24 using statistical features derived from Geostationary Operational Environmental Satellites (GOES) proton and X-ray flux measurements. 
They compared support vector machine and XGB classifiers and found that XGB generally provided stronger performance.

Chatterjee et al.\cite{Chatterjee_2024} developed MEMPSEP, an ensemble of convolutional neural networks \cite{Lecun_1998} that combines full-disk magnetogram sequences with in situ and derived parameters to produce probabilistic forecasts of SEP occurrence. 
Rather than focusing only on binary classification, MEMPSEP emphasized calibrated event probabilities and associated uncertainty. The model achieved a Brier score \cite{Brier_1950} of 0.14 and a TSS of 0.63.

Hosseinzadeh et al. \cite{Hosseinzadeh_2025} further developed an end-to-end ensemble framework for predicting ~100 MeV SEP events using three distinct modalities: Solar activity parameters, proton flux time series, and EUV active-region polygon data. 
Models were first evaluated separately for each modality and subsequently combined in an ensemble, which achieved recalls of 0.80 and 0.75 for balanced and imbalanced data settings, respectively.

\textbf{Remark. }Building on this framework \cite{Hosseinzadeh_2025}, our study incorporates additional flare and interplanetary parameters and multiple proton energy channels, together with systematic hyperparameter optimization of the classification models.   These extensions allow us to examine whether each modality provides complementary predictive information after optimizing the individual classifiers with the expanded input data. 

\section{Data} \label{sec:Data}

In this paper, we included 37 SEP events and 37 non-SEP events observed from 1997 to 2012 in three data modalities: tabular data indicating solar event characteristics, time series data from high-energy proton flux observations, and polygon data capturing spatial information of active regions derived from EUV. 
We collected SEP events from \cite{GSEP} and non-SEP events from the Heliophysics Event Knowledgebase (HEK)\footnote{https://www.lmsal.com/isolsearch}.
Table~\ref{tab:Data_modality} summarizes the data modalities and their preprocessing methods used in this work.

\subsection{Tabular Data}

The tabular dataset contains background solar conditions associated with each flare event and was constructed using event records obtained from the HEK. Six features were used: sunspot count, active region count, flare class, flare X-ray fluence, flare duration, and solar wind speed.

Sunspot and active region counts characterize the overall level of solar magnetic activity preceding each flare, while the flare class, flare X-ray fluence, and flare duration represent the intensity of the solar eruption related to SEP events. 
The solar wind speed characterizes the flow speed of the solar wind plasma and provides information on the interplanetary conditions relevant to SEP propagation. The solar wind speed characterizes the flow speed of the solar wind plasma, while $B_x$ describes the Sun–Earth component of the interplanetary magnetic field. 
Together, these parameters provide information on the transport conditions and magnetic configuration through which energetic particles propagate.

\begin{figure*}[!htbp]\vspace{-0.2in}
\centerline{\includegraphics[width=\linewidth]{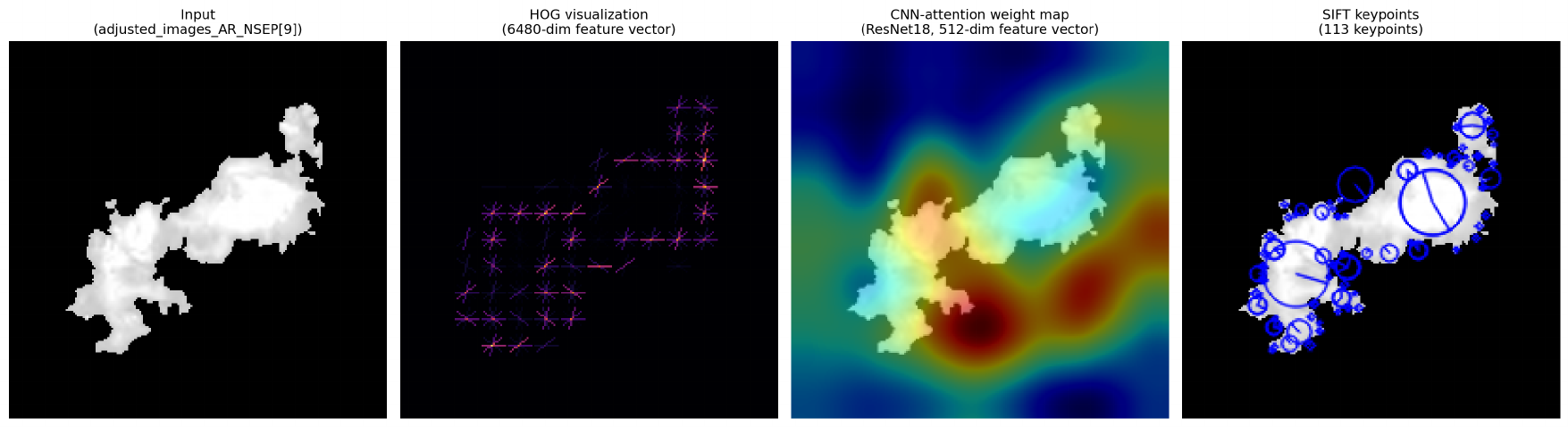}}\vspace{-0.15in}
\caption{Example of polygon data and the corresponding feature extraction results. From left to right, the panels show the masked EUV 304~\AA\ active region used for feature extraction, followed by visualizations of the features extracted using HOG, attention, and SIFT, respectively. 
}\vspace{-0.25in}
\label{fig:Polygon_data}
\end{figure*}

\subsection{Time Series Data}
The time series dataset consists of proton flux measurements obtained from GOES. We use measurements from the P3 (8.7--14.5 MeV), P6 (84--200 MeV), and P9 (420--510 MeV) proton channels. 
For each event, a six-hour observation window preceding the flare was selected to construct the time series input.

The P6 channel measures proton flux in the 84--200 MeV energy range, while the P3 and P9 channels provide complementary measurements at lower and higher proton energies, respectively.
To reduce differences in background proton flux levels among events, each six-hour time series was standardized using Z-score normalization. For a proton flux value $x_i$ at time $i$, the normalized value $z_i$ is given by \begin{equation*}
z_i = \frac{x_i-\mu}{\sigma},
\end{equation*} where $\mu$ and $\sigma$ are the mean and standard deviation of the proton flux values within the corresponding six-hour observation window, respectively. This transformation centers each time series around zero and scales it to unit standard deviation.

\subsection{Active Region Polygon Data}

The active region EUV images characterize the spatial properties of active regions associated with each event. The images were obtained from the Helioviewer platform\footnote{https://helioviewer.org/} using observations from the Solar and Heliospheric Observatory (SOHO) Extreme Ultraviolet Imaging Telescope (EIT) \cite{1995SoPh..162..291D} at 304~\AA. For each event, the parent AR associated with the corresponding solar flare was identified and represented using a minimum bounding rectangle.

To focus on regions of enhanced EUV emission, a binary mask was applied to the EUV active region data. 
This process filters out smaller bright features, allowing only the largest AR segment to be retained.
We then applied three feature extraction methods to capture spatial information from the active regions: histogram of oriented gradients (HOG) \cite{Dalal_2005}, scale-invariant feature transform (SIFT) \cite{Lowe_2004}, and an attention mechanism \cite{Bahdanau_2014, Vaswani_2017}.
Fig.~\ref{fig:Polygon_data} shows an example of the polygon data alongside the corresponding feature extraction results, illustrating how each method captures spatial information from the same masked EUV image. 
The resulting region data describe the location, extent, and spatial structure of the flare-producing AR, providing information on where the relevant solar activity is concentrated. 
This spatial information complements the temporal measurements from the GOES time series data and allows the model to incorporate both the temporal evolution and spatial characteristics of solar activity associated with SEP occurrence.

In addition, we used the original EUV patch data without applying the above feature extraction methods as input to deep learning models, allowing them to directly learn the spatial characteristics of the polygon data.

\section{Methods} \label{sec:Methods}

\subsection{Modeling Methods}
To evaluate different machine learning approaches for SEP event classification, we considered several classification algorithms with different data modalities.

\textbullet\ Random Forest \cite{Breiman_2001}: Random forest (RF) is an ensemble method that combines predictions from multiple decision trees. Each tree is trained using randomly selected samples and features, allowing the model to capture nonlinear relationships while reducing dependence on individual trees.

\textbullet\ Support Vector Machine \cite{Vapnik_2000}: Support vector machine (SVM) separates classes by identifying a decision boundary that maximizes the margin between them. Kernel functions can also be used to model nonlinear class boundaries.

\textbullet\ Logistic Regression \cite{Cox_1958}: Logistic regression (LR) is a linear classification method that estimates the probability of a class using a logistic function. It provides a simple baseline for binary classification tasks.

\textbullet\ Time Series Forest \cite{Deng_2013}: Time series forest (TSF) is an ensemble learning method designed for time series data. It extracts statistical features, such as the mean, standard deviation, and slope, from randomly selected temporal intervals and uses these features to construct decision trees.

\textbullet\ XGBoost \cite{Chen_2016}: XGBoost (XGB) is a gradient-boosting method that builds decision trees sequentially, with each new tree improving upon the predictions of the preceding trees. Regularization is incorporated to control model complexity and improve generalization.


\textbullet\ Multilayer Perceptron \cite{Goodfellow_2016}: A multilayer perceptron (MLP) is a feed-forward neural network composed of multiple fully connected layers. Nonlinear activation functions allow the network to learn complex relationships between input features and output classes.

\textbullet\ Long Short-Term Memory \cite{Hochreiter1997LSTM}: Long short-term memory (LSTM) is a recurrent neural network designed to capture temporal features in sequential data. It uses gating mechanisms to control the flow of information, allowing the model to learn both short- and long-term patterns in time series data.

\textbullet\ Transformer \cite{Vaswani_2017}: The Transformer is a neural network architecture that uses self-attention mechanisms to capture relationships between different positions in a sequence. By assigning different attention weights to each position, the model can identify important temporal patterns and capture dependencies across the input sequence.

\textbullet\ Residual Network \cite{he2016residual}: A residual network (ResNet) is a deep convolutional neural network \cite{Lecun_1998} that uses skip connections to facilitate the training of deep architectures. These connections allow information to bypass intermediate layers, reducing optimization difficulties associated with increasing network depth. In this study, we used ResNet-34 to extract spatial features from EUV images for SEP event classification.

\textbullet\ Ensemble Learning \cite{Kittler_1998}: Ensemble learning combines predictions from multiple models to obtain a final classification. Here, models trained on different data modalities are integrated by averaging their predicted class probabilities.

\begin{table}[!htbp]\vspace{-0.2in}
    \caption{Summary of Modeling Methods Across Data Modalities}\vspace{-0.1in}
    \label{tab:Modeling methods}
    \centering
    \small
    \begin{tabular}{l l l}
        \toprule
        Model & Data Modality \\
        \midrule
        RF & Tabular, Time series, Polygon  \\
        SVM & Tabular, Time series, Polygon  \\  
        XGB & Tabular, Time series, Polygon  \\
        LR & Tabular, Time series, Polygon  \\        
        TSF & Time series \\
        MLP & Tabular, Time series, Polygon  \\
        LSTM & Time series \\
        Transformer & Time series \\
        ResNet-34 & Polygon \\
        \bottomrule
    \end{tabular}\vspace{-0.1in}
\end{table}
Table \ref{tab:Modeling methods} summarizes the modeling methods applied to each data modality. 
RF, SVM, XGB, and LR were applied to all modalities because the first three can analyze nonlinear relationships without requiring assumptions specific to a particular data type, allowing them to serve as common models for comparison, and LR was used as a simple linear baseline.
TSF was considered only for the time series data because it is specifically designed to capture temporal structure.
For modalities with more complex feature representations, additional deep learning methods, including MLP, LSTM, Transformer, and ResNet were applied to examine whether they could better capture nonlinear relationships and interactions between input features.


To optimize the model hyperparameters, we used two complementary search strategies.
Grid search was applied to the tabular and time series data modalities to evaluate all predefined hyperparameter combinations. 
For the polygon-data experiments, Bayesian optimization \cite{gnanasambandam2025deep,shen2023multi} was applied to SVM, RF, and XGBoost, using the results of previous evaluations to guide the selection of subsequent hyperparameter configurations. 
MLP hyperparameters were tuned separately using grid search.
All hyperparameter tuning was performed using stratified 5-fold cross-validation with accuracy as the optimization metric.

\subsection{Evaluation Methods}

To evaluate our classification model, we used accuracy and TSS. Accuracy measures the proportion of correct predictions among all predictions and is defined as
\[
\mathrm{Accuracy} = \frac{TP + TN}{TP + TN + FP + FN}
\]
where TP, TN, FP, and FN denote true positives, true negatives, false positives, and false negatives, respectively.

The TSS is defined as
\begin{equation*}
    \mathrm{TSS}
    =
    \frac{\mathrm{TP}}{\mathrm{TP}+\mathrm{FN}}
    -
    \frac{\mathrm{FP}}{\mathrm{FP}+\mathrm{TN}} .
    \label{eq:tss}
\end{equation*}
TSS ranges from $-1$ to $1$, where $1$ indicates perfect classification, $0$ represents no skill, and negative values indicate performance worse than random prediction.

To evaluate the classification models' generalization performance, we used 5-fold cross-validation. 
The full dataset was randomly divided into 5 stratified folds, each with approximately equal numbers of SEP and non-SEP events.
In each iteration, we used one fold as the test set and the remaining four folds to train the model. This procedure was repeated 5 times so that each fold was used once for testing. Accuracy and TSS were calculated for each test fold, and the final performance was obtained by averaging the scores across the five folds.

\section{Results} \label{sec:Results}


\begin{figure}[!htbp]\vspace{-0.1in}
\centering
\includegraphics[width=1.0\linewidth]{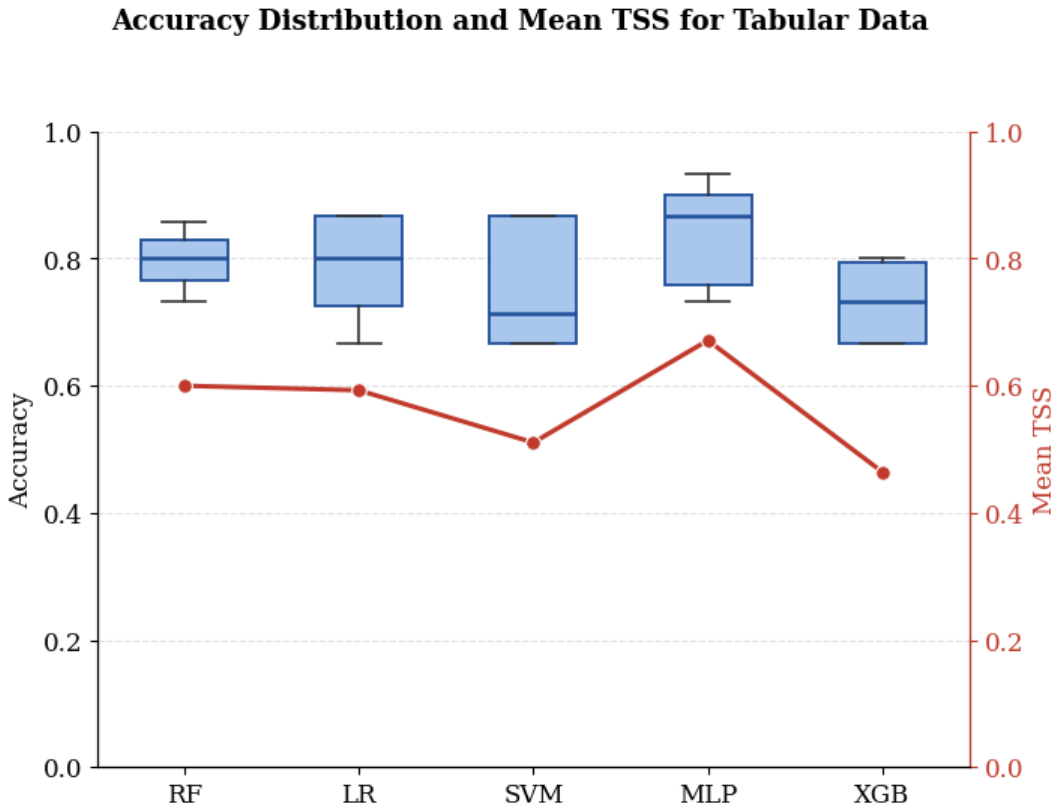}\vspace{-0.1in}
\caption{
Classification performance of the models using tabular data. Blue bars indicate accuracy distribution, while red dots represent mean TSS.
}\vspace{-0.1in}
\label{fig:tabular_accuracy_tss}
\end{figure}

Fig.~\ref{fig:tabular_accuracy_tss} shows the performance of classification models for tabular data. 

The MLP model achieved the best performance, with a mean accuracy of (83.71 $\pm$ 7.81)\% and a mean TSS of 0.67 $\pm$ 0.16, where the uncertainties represent the standard deviations across the five folds.

The MLP model achieves the best overall performance on tabular data, with the highest mean TSS and median accuracy. 
Although its accuracy varies across the data folds, the MLP generally shows higher accuracy than the other models. 
In contrast, the RF model exhibits the smallest variability across folds, indicating more consistent performance, but its mean TSS is lower than that of the MLP. 
The LR model achieves a mean TSS comparable to RF, although its accuracy shows greater variability across folds. 
The SVM and XGB models show lower overall performance, particularly in terms of mean TSS.
These results suggest that the MLP is the most effective classifier for tabular data in this study.


\begin{figure}[!htbp]\vspace{-0.1in}
\centering
\includegraphics[width=1.0\linewidth]{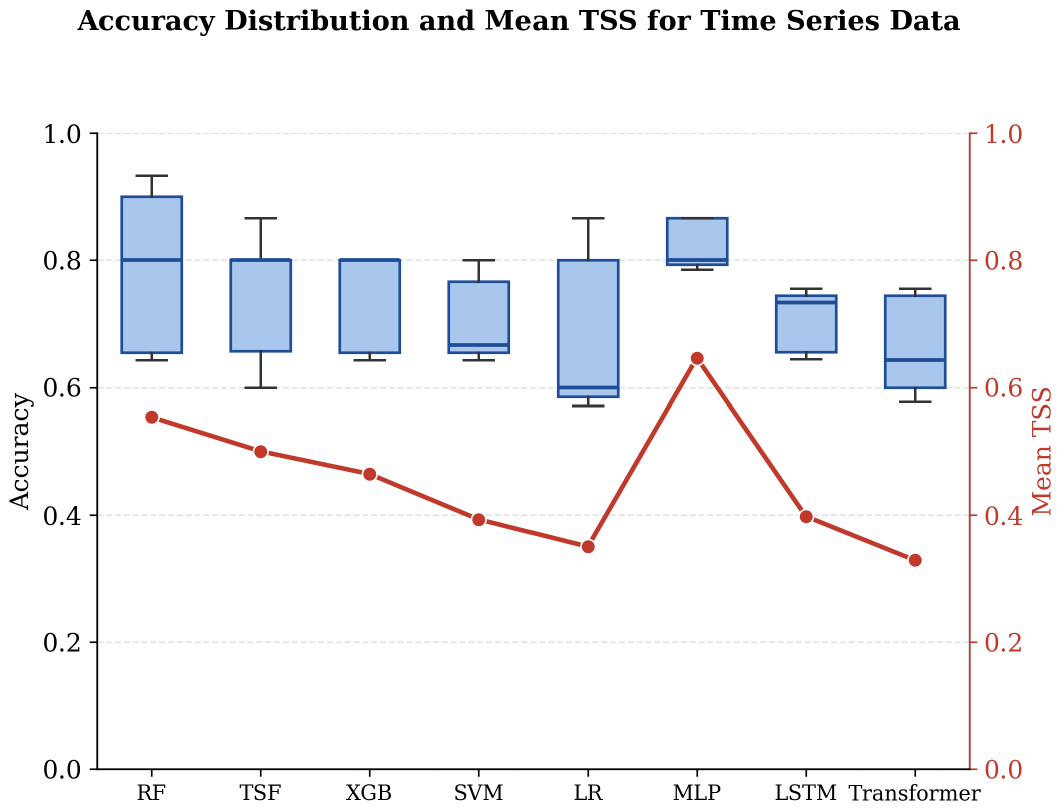}\vspace{-0.1in}
\caption{
Classification performance of the models using time series data.
}\vspace{-0.2in}
\label{fig:ts_accuracy_tss}
\end{figure}

Fig.~\ref{fig:ts_accuracy_tss} presents the performance of the models for time series data. The MLP model shows the best performance, with a mean accuracy of (82.38 $\pm$ 3.96)\% and a mean TSS of 0.65 $\pm$ 0.08.

The MLP model achieves the best performance on time series data, with the highest mean TSS and relatively consistent accuracy across the data folds. 
Although the RF model achieves comparable accuracy, its mean TSS is lower than that of the MLP. 
The LSTM and Transformer models show lower performance despite their ability to capture temporal dependencies. 
This may be due to the limited size of the training dataset, which makes it difficult for these models to learn complex temporal relationships. 
In contrast, the MLP may be able to capture relevant patterns in the time series data without requiring more complex sequence modeling.


\begin{figure}[!htbp]\vspace{-0.1in}
\centering
\includegraphics[width=1.0\linewidth]{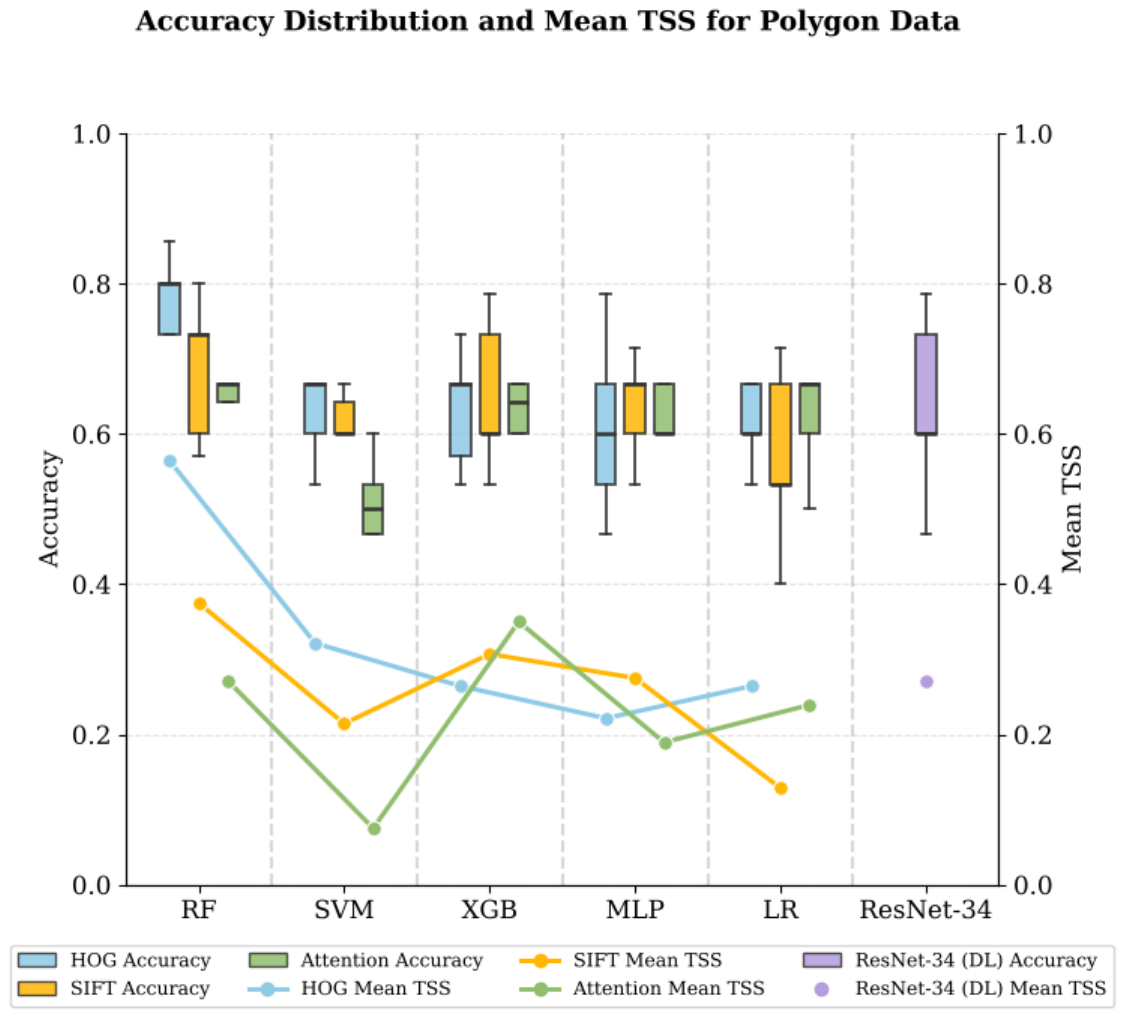}\vspace{-0.1in}
\caption{
Classification performance of the models using polygon data. 
}\vspace{-0.1in}
\label{fig:polygon_accuracy_tss}
\end{figure}

Fig.~\ref{fig:polygon_accuracy_tss} shows the classification results obtained from the polygon data.
In terms of mean TSS, RF and SVM performed best with HOG, while XGB and MLP performed best with attention and SIFT, respectively.

Among the compared models, the RF model shows the best performance with a mean accuracy of (78.48 $\pm$ 5.24)\% and a mean TSS of 0.56 $\pm$ 0.11.

The higher performance of the RF model may be related to its ensemble structure, in which multiple decision trees capture different combinations of spatial and geometric features, allowing complex patterns in the polygon data to be represented more effectively.
The ResNet-34 model shows lower performance than the RF model, particularly in terms of mean TSS. 
Although ResNet can directly learn spatial features from the input images, its performance may have been limited by the relatively small training dataset, which makes it difficult to learn complex spatial representations effectively.

\begin{figure}[!htbp]\vspace{-0.1in}
\centering
\includegraphics[width=1.0\linewidth]{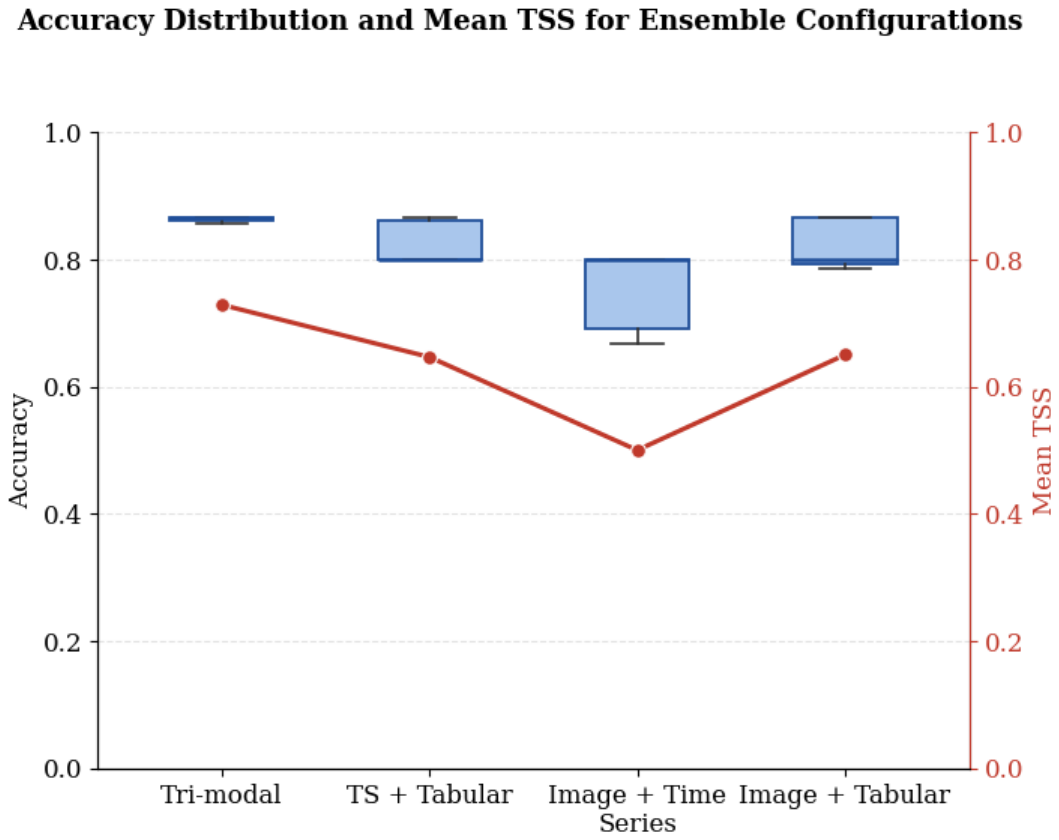}\vspace{-0.1in}
\caption{
Classification performance of the ensemble models.
}
\label{fig:ensemble_boxplot}\vspace{-0.1in}
\end{figure}

Fig.~\ref{fig:ensemble_boxplot} shows the classification performance of ensemble configurations constructed by considering all classifiers tested for each data modality. 
The best-performing ensemble model consisted of RF for tabular data, TSF for time series data, and RF with HOG features for polygon data, achieving a mean accuracy of (86.48 $\pm$ 0.43)\% and a mean TSS of 0.73 $\pm$ 0.01.
Notably, this combination differed from the selection of the individually best-performing classifiers for each modality.
This may be explained by the complementary nature of their predictions. 
For example, a classifier with lower individual performance may provide more accurate probability estimates for events misclassified by other classifiers, while its own errors may be compensated for by their predictions. 
Consequently, combining the best-performing individual classifiers does not necessarily result in the best ensemble performance when using probability averaging.
We also applied threshold optimization to evaluate whether adjusting the classification threshold could improve ensemble performance. 
However, the best-performing ensemble achieved its highest performance at a threshold of 0.5, which is the default value. 
This indicates that threshold optimization did not provide additional performance improvement for the selected ensemble.

\begin{table*}[t]
\centering
\caption{Optimized hyperparameters of the best-performing models.}\vspace{-0.1in}
\label{tab:best_hyperparameters}
\small
\renewcommand{\arraystretch}{1.3}
\begin{tabularx}{\textwidth}{
    @{}
    >{\raggedright\arraybackslash}p{0.11\textwidth}
    >{\raggedright\arraybackslash}p{0.22\textwidth}
    >{\raggedright\arraybackslash}X
    @{}
}
\hline
\textbf{Modality} & \textbf{Model} & \textbf{Hyperparameters} \\
\hline

Tabular
& MLP
& hidden\_layer\_sizes = (128, 64),
  alpha = $5.59 \times 10^{-5}$,
  solver = lbfgs,
  max\_iter = 500 \\

Time series
& MLP
& hidden\_layer\_sizes = (100,),
  alpha = 0.0176,
  solver = lbfgs,
  max\_iter = 500 \\

Polygon
& Random Forest
& n\_estimators = 260,
  max\_depth = 24,
  min\_samples\_split = 11,
  min\_samples\_leaf = 4,
  max\_features = sqrt,
  bootstrap = False \\

Ensemble
& Tri-modal
  (Tabular: RF,
  Time series: TSF,
  Polygon: RF)
& \textbf{Tabular -- RF:}
  n\_estimators = 50,
  max\_depth = None,
  max\_features = log2,
  min\_samples\_leaf = 2,
  min\_samples\_split = 2,
  bootstrap = False
  \newline
  \textbf{Time series -- TSF:}
  n\_estimators = 200,
  min\_interval = 5
  \newline
  \textbf{Polygon -- RF:}
  Same as the best-performing polygon model. \\

\hline
\end{tabularx}\vspace{-0.2in}
\end{table*}

Table~\ref{tab:best_hyperparameters} summarizes the optimized hyperparameters of the best-performing individual classifiers for each data modality and the classifiers selected for the best ensemble model. 
The tabular MLP model used two hidden layers with 128 and 64 neurons, whereas the time series MLP model used a single hidden layer with 100 neurons. 
For polygon data, the best-performing model was RF with HOG features, using 260 decision trees with a maximum depth of 24.
The final ensemble model employed RF with 50 trees for tabular data and TSF with 200 trees for time series data, while retaining the same HOG-based RF model for polygon data.

\begin{table}[t]
\centering
\caption{Confusion matrices of the best-performing models.}\vspace{-0.1in}
\label{tab:confusion_matrix}
\small
\renewcommand{\arraystretch}{1.2}
\setlength{\tabcolsep}{5pt}
\begin{tabular}{lcccc}
\hline
\textbf{Model} & \textbf{TP} & \textbf{FP} & \textbf{FN} & \textbf{TN} \\
\hline
Tabular: MLP         & 31 & 6 & 6 & 31 \\
Time series: MLP     & 31 & 7 & 6 & 30 \\
Polygon: RF + HOG    & 28 & 7 & 9 & 30 \\
Ensemble: Tri-modal   & 31 & 4 & 6 & 33 \\
\hline
\end{tabular}\vspace{-0.2in}
\end{table}

Table~\ref{tab:confusion_matrix} presents the confusion matrix results of the best-performing models based on the combined predictions from all five test folds.
True positive (TP) indicates an SEP event correctly classified as an SEP event, while false positive (FP) indicates a non-SEP event incorrectly classified as an SEP event. False negative (FN) indicates an SEP event incorrectly classified as a non-SEP event, and true negative (TN) indicates a non-SEP event correctly classified as a non-SEP event. 
Compared with the best-performing individual model, the tabular MLP, the final ensemble reduced the number of FP from 6 to 4 while maintaining the same number of TP and FN. 
This indicates that the ensemble improved classification performance primarily by reducing false alarms without increasing missed SEP events.

\section{Conclusion and Discussion} \label{sec:Conclusion_Discussion}

In this work, we investigated a multi-modal ensemble approach to predict SEP events, combining tabular data for solar activity features, time series data for various channels of solar proton observations, and polygon data for active region information. 
For each modality, we performed model selection over a set of candidate classifiers. 
Grid search was applied to the tabular and time series data modalities, while Bayesian optimization was applied to SVM, RF, and XGBoost for the polygon-data experiments.

We then considered all tuned models for each data modality when evaluating ensemble configurations.

For the individual data modalities, the MLP model achieved the best performance on tabular and time series data, with mean accuracies of (83.71 $\pm$ 7.81)\% and (82.38 $\pm$ 3.96)\% and mean TSS values of 0.67 $\pm$ 0.16 and 0.65 $\pm$ 0.08, respectively. 
For polygon data, the RF model achieved the best performance, with a mean accuracy of (78.48 $\pm$ 5.24)\% and a mean TSS of 0.56 $\pm$ 0.11.
By combining the three data modalities, the ensemble model achieved the best overall performance, with a mean accuracy of (86.48 $\pm$ 0.43)\% and a mean TSS of 0.73 $\pm$ 0.01. 
This ensemble consisted of RF for tabular data, TSF for time series data, and RF with HOG features for polygon data.

These results demonstrate that combining models trained on different data modalities can improve predictive performance beyond that of individual models. 
The best performance was achieved by integrating all three data modalities, even though two of the selected classifiers were not the best-performing models for their respective modalities.
This suggests that ensemble performance depends not only on the individual performance of each classifier but also on how their predictions complement one another. 
By combining classifiers that may compensate for each other's prediction errors, ensemble learning can achieve better overall performance than individual classifiers.

The MLP model achieved the best performance on tabular and time series data, outperforming LSTM and Transformer on the time series data. 
For polygon data, the RF model with HOG features outperformed ResNet-34. 
The relatively lower performance of LSTM, Transformer, and ResNet-34 may be related to the limited size of the training dataset, which could make it difficult for these models to learn complex temporal and spatial patterns effectively. 
In contrast, the MLP may be able to capture relevant relationships in the input data without requiring explicit temporal modeling. 
Similarly, the RF model may benefit from predefined HOG features, allowing it to identify useful spatial patterns without learning feature representations directly from images. 
These results suggest that more complex model architectures do not necessarily provide better predictive performance, particularly when training data are limited.

The polygon data used in this study were derived from a single EUV 304~\AA\ observation, which primarily samples the upper chromosphere and transition region. 
Although these data provide spatial information on the active region associated with the SEP event, relying on a single wavelength may limit the range of physical and morphological information available to the model. 
To address this limitation, future work will incorporate additional spatial data that can capture more diverse characteristics of solar activity, such as solar magnetograms and EUV 193~\AA\ observations.

\section*{Acknowledgment}
We thank the numerous team members who have contributed to the success of the GOES and SOHO missions. We also thank the Helioviewer project team for providing and maintaining the platform used in this study.  We thank contributors to Scikit-learn, PyTorch, NumPy, and the Matplotlib open-source package. The NJIT and SHSU research team was supported by NASA grants 80NSSC24M0174 and 80NSSC26K1242. Portions of this work were performed on High Performance Computing resources provided by the Advanced Research Computing Services team at NJIT.



\bibliographystyle{IEEEtran}
\bibliography{Reference}




\end{document}